\documentclass[12pt]{article}
\usepackage{scicite}

\usepackage{times}

\usepackage{hyperref}
\usepackage{amsmath}
\usepackage{amsfonts}
\usepackage{amssymb}
\usepackage{graphicx}
\usepackage[FIGTOPCAP,raggedright,nooneline]{subfigure}
\usepackage{float}
\usepackage{longtable}
\usepackage{subfigure}
\usepackage{amsfonts}
\usepackage{amsthm}
\usepackage{amsmath,amssymb}
\usepackage{bbold}
\usepackage[normalem]{ulem}
\usepackage{comment}
\usepackage{breakurl}
\usepackage{multirow}%
\usepackage{amsmath,amssymb,amsfonts}%
\usepackage{amsthm}%
\usepackage{mathrsfs}%
\usepackage{booktabs}%
\usepackage{lineno}
\usepackage{tablefootnote}
\usepackage{caption}
\usepackage[title]{appendix}%
\usepackage{xcolor}%
\usepackage{manyfoot}%
\usepackage{hyperref}
\usepackage{afterpage}
\usepackage{ulem}
\usepackage{chapterbib}
\hypersetup{colorlinks = true, linkcolor = black}
\newenvironment{sciabstract}{%
\begin{quote} \bf}
{\end{quote}}

\newcommand{\ket}[1]{\left\vert#1\right\rangle}
\newcommand{\bra}[1]{\left\langle#1\right\vert}

\title{Experimental Observation of the Operational Quantum Speed Limit}

\author
{Ben Wang${}^{1 \dagger},$ Qianyi Wang${}^{2 \dagger},$ Huai-Ming Yu${}^{3},$ Jun Wang${}^{2},$ \\
Liang Xu${}^{2 \ast},$ Jing Liu ${}^{3 \ast},$ Lijian Zhang${}^{2 \ast}$\\
\\
\normalsize{${}^{1}$School of Materials Science and Physics,}\\
\normalsize{China University of Mining and Technology, Xuzhou, 221116, China, }\\
\normalsize{${}^{2}$National Laboratory of Solid State Microstructures, }\\
\normalsize{Key Laboratory of Intelligent Optical Sensing and Manipulation, }\\
\normalsize{and Collaborative Innovation Center of Advanced Microstructures, }\\
\normalsize{College of Engineering and Applied Sciences and School of Physics,}\\
\normalsize{Jiangsu Physical Science Research Center,}\\
\normalsize{Nanjing University, Nanjing, 210093, China}\\
\normalsize{${}^{3}$Center for Theoretical Physics and School of Physics and Optoelectronic Engineering,}\\
\normalsize{Hainan University, Haikou, Hainan, 570228, China}\\
\normalsize{$^\dagger$These authors contributed equally to this work.}\\
\normalsize{$^\ast$Corresponding author. E-mail: liangxu.ceas@nju.edu.cn (L.Xu)}\\
\normalsize{$^\ast$Corresponding author. E-mail: jing.liu@hainanu.edu.cn (J.Liu)}\\
\normalsize{$^\ast$Corresponding author. E-mail: lijian.zhang@nju.edu.cn (L.J.Zhang)}\\
}

\date{}

\begin{document} 
\captionsetup[table]{labelfont={bf},name={Table},labelsep=period}
\captionsetup[figure]{labelfont={bf},name={Fig.},labelsep=period}

\baselineskip24pt


\maketitle

\begin{sciabstract}
\textbf{Abstract:} Influenced by the success of the Mandelstam-Tamm bound, most existing tools for describing the quantum speed limit (QSL) are lower-bound-type tools.  {In experimental studies, lower-bound-type QSLs are typically evaluated using measured dynamical observables, such as state overlaps or expectation values. These measurements allow the bounds to be assessed from the observed dynamics, but do not necessarily establish whether a bound is attainable as the minimum time required to reach a prescribed target. Here, using a photonic platform with a calibrated effective evolution time, we experimentally investigate the operational definition of quantum speed limit (OQSL) and identify the earliest evolution time at which the target condition is met.} In the multilevel system, experimental results confirm the theoretical prediction that mixed states are faster at reaching a given Bloch angle compared to pure states. Regarding spontaneous emission processes, our experiment reveals a counterintuitive phenomenon predicted by OQSL that increasing impurity can accelerate evolution. Our work not only exhibits the true physics behind the QSL, but also provides a new prospect for the application of mixed states. 
\end{sciabstract}

\section*{Introduction}

The Mandelstam-Tamm (MT) bound ~\cite{mandelstam1945uncertainty} not only provided an uncontroversial physical meaning of the time in the energy-time 
uncertainty relation, but also initiated the field of quantum speed limit (QSL), which focuses on the characterization of the minimum time to fulfill a given 
target in various quantum processes. Nowadays, QSLs have found extensive applications in the field of quantum metrology~\cite{PhysRevLett.119.010403,PhysRevA.85.052127}, 
quantum control~\cite{PhysRevLett.103.240501,PhysRevLett.111.260501,PhysRevLett.118.100602,PhysRevLett.118.100601}, communication~\cite{PhysRevLett.46.623},
information processing~\cite{RN36}, and adiabatic evolution~\cite{Xu2019,PhysRevLett.132.213602}.

Inspired by the success of the MT bound, most existing tools to depict the QSL are lower-bound-type (LBT) tools~\cite{Giovannetti-Lloyd2003,Giovannetti-Lloyd2004,JonesKok2010pra,Zwierz2012pra,Braunstein1995pra,BRAUNSTEIN1996AOP,Campo2013,Deffner2013,Taddei2013,Mondal2016,PhysRevX.12.011038,PhysRevLett.120.070401}. The advantage of LBT QSLs is that they 
are usually simple to calculate. However, the significant disadvantage is that it is very difficult to achieve them in most practical scenarios. 
For instance, the MT bound, Margolus-Levitin (ML) bound~\cite{MARGOLUS1998188}, or their unified bound~\cite{PhysRevLett.103.160502} is only attainable for a specific type of 
two-level pure states under the condition of zero ground energy. The difficulty in achieving LBT QSLs  makes these tools conceptual and hinders revealing 
the true behaviors of the evolution time reaching the target since the behaviors of an unattained lower bound may not be equivalent to those of the evolution time, especially in multilevel systems and open quantum systems. It is quite possible that in some cases, these two quantities exhibit uncorrelated or even contradictory behaviors. 

On the other hand, LBT QSLs usually rely on the initial state. From the perspective of searching for the minimum time to reach a given target, if we consider a specific state and specific dynamics, it is difficult for LBT QSLs to evaluate this minimum time since we can directly determine whether and when this state can reach the target under the given dynamics by computing its dynamics. The scenarios where LBT QSLs are applicable are those in which direct computation of the dynamics is too difficult, such as in some many-body systems. However, even in these scenarios, computing LBT QSLs may also be challenging. Therefore, a tool that does not depend on the initial state would be more useful when dealing with fixed dynamics since it at least reflects the capability of these dynamics to achieve the given target.
\begin{figure}
\centering    \includegraphics[width=0.7\linewidth]{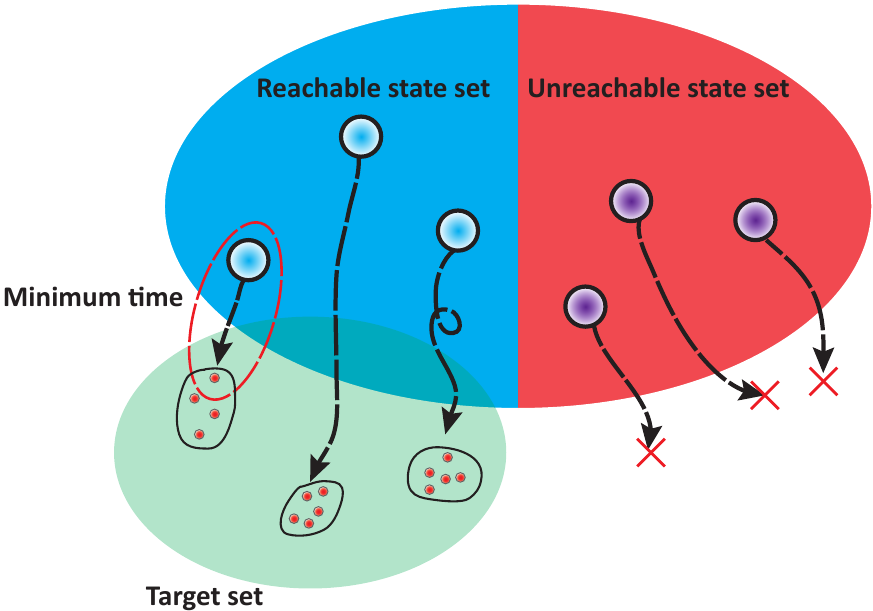}
    \caption{\textbf{Schematic illustration of the operational quantum speed limit (OQSL).}
For fixed dynamics and a prescribed target, initial states are classified into reachable and unreachable sets, shown in blue and red, respectively.
The green region represents the target set.
Blue and purple circles denote initial states in the reachable and unreachable sets, respectively.
Black arrows illustrate evolution trajectories, whereas red crosses indicate failure to reach the target.
The red dashed ellipse highlights an optimal trajectory.
The OQSL is the minimum first target-reaching time over the reachable initial-state set.
An initial state attaining this minimum is an optimal state.}
    \label{fig1}
\end{figure}

For the sake of finding the minimum time to fulfill a given target, the operational definition of quantum speed limit (OQSL) has been 
proposed~\cite{PhysRevResearch.2.023299,Zhang2023,PhysRevA.104.052432} recently based on the concept of the reachable state set, which contains all the states 
that can realize a given target (see Fig.~\ref{fig1}). The OQSL is then obtained by optimizing the evolution time to reach the target for all states in the reachable state set. The 
OQSL has two advantages, including the independence of states and rigorous attainability in the experiments. 
 {In most experimental investigations of LBT QSLs, experimentally accessible observables, such as state overlaps or time-dependent expectation values, are measured to evaluate a QSL bound \cite{Ness2021,Pires2024}. Such a bound is generally inferred from the observed evolution and provides a lower limit on the evolution time, rather than directly determining the minimum time required to reach a prescribed target state. By contrast, the OQSL is formulated for a specified target and identifies the minimum evolution time required to reach that target within the considered dynamics.}  {Here, we exploit precise control of the implemented Hamiltonian and calibration of the effective evolution-time parameter in a linear-optical platform to experimentally verify OQSL attainability in multilevel and open-system dynamics.}

\begin{figure*}[tp]
\centering
\includegraphics[width=\linewidth]{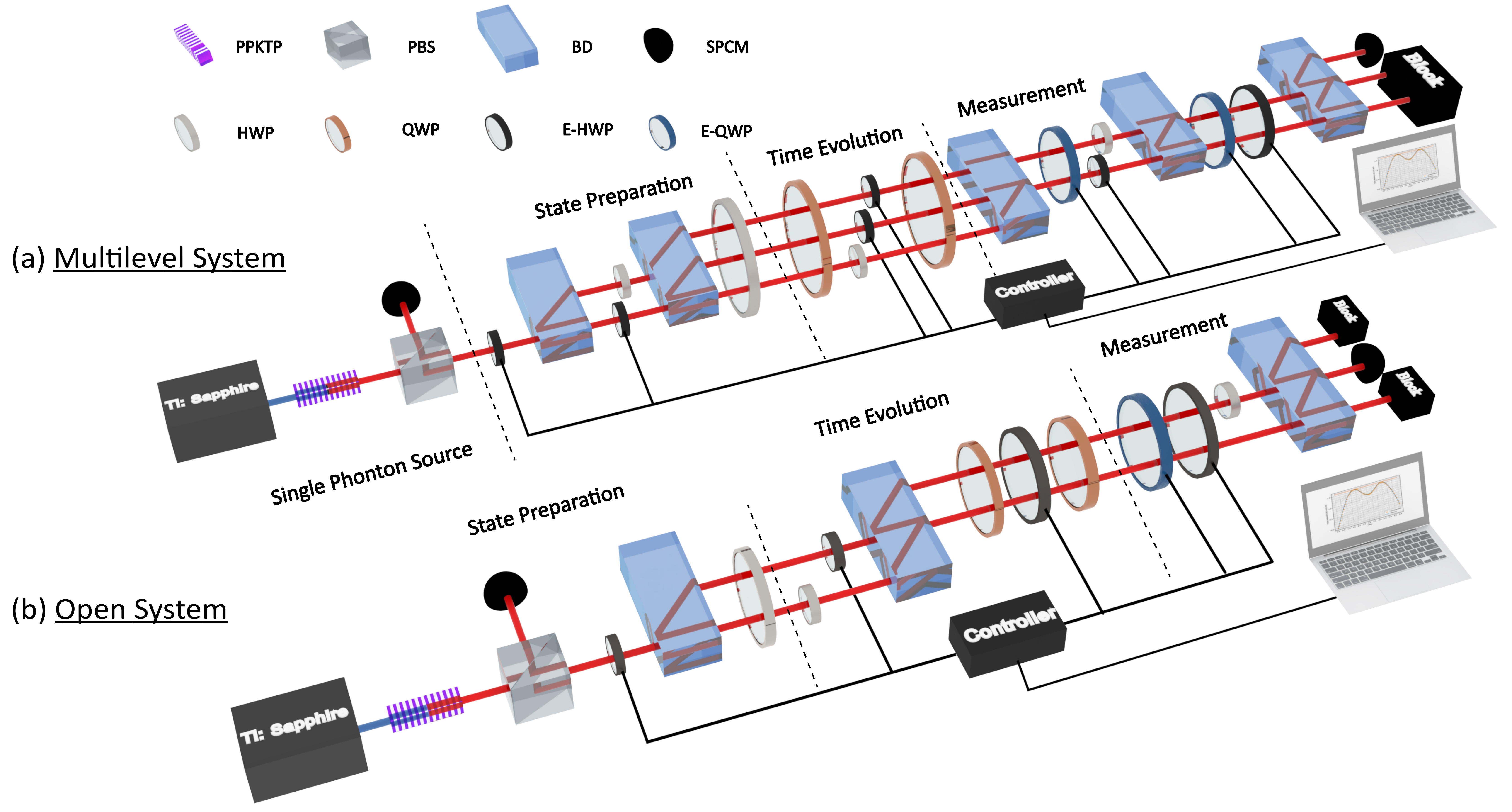}
\caption{\textbf{Photonic implementations of the unitary qutrit dynamics and the spontaneous-emission qubit channel.}
Photon pairs are generated by spontaneous parametric downconversion in a periodically poled potassium titanyl phosphate (PPKTP, KTiOPO$_4$) crystal.
The crystal is pumped by frequency-doubled Ti:sapphire laser pulses.
A polarizing beam splitter separates the photon pair.
The transmitted photon enters the experiment and is heralded by detection of the reflected photon.
(a) The qutrit is encoded in three optical path modes for the implementation of unitary dynamics.
(b) The system qubit is encoded in polarization, with optical paths serving as an ancillary degree of freedom for channel simulation.
In both setups, dashed lines separate the state-preparation, time-evolution, and measurement modules.
Red lines indicate optical propagation paths.
PBS, polarizing beam splitter; BD, beam displacer; SPCM, single-photon counting module.
HWP, half-wave plate; QWP, quarter-wave plate; E-HWP, electronically controlled half-wave plate; E-QWP, electronically controlled quarter-wave plate.}
\label{fig:implementation}
\end{figure*}
\section*{Results}

\subsection*{Theoretical framework}

Denote $\Theta$ as any type of metric or tool to quantify the target and $\Theta_{\mathrm{tar}}$ as the corresponding target value. Then the reachable state set 
$\mathcal{S}$ is defined by $\mathcal{S}=\{\rho|\rho\in \mathcal{Q}~\&~\Theta(\rho,t)=\Theta_{\mathrm{tar}}, \exists t\}$~\cite{PhysRevResearch.2.023299,Zhang2023}, 
where $\rho$ is the initial quantum state and $t$ is the evolution time. $\mathcal{Q}$ is the concerned set of states and can be taken as the whole state space if 
no specific set needs to be considered. With the set $\mathcal{S}$, the OQSL $\tau$ is defined by~\cite{PhysRevResearch.2.023299,Zhang2023}
\begin{eqnarray}
\tau &:= & \min_{\rho\in \mathcal{S}} t \nonumber \\
& & \mathrm{subject}\ \mathrm{to}\ \Theta(\rho,t)= \Theta_{\mathrm{tar}}.
\end{eqnarray}
 {Here, the dynamics and the target quantity \(\Theta_{\mathrm{tar}}\) are specified in advance. The reachable state set \(S\) contains precisely those initial states for which the prescribed target \(\Theta_{\rm tar}\) can be attained at a finite evolution time. The OQSL is obtained by minimizing the first target-reaching time over this set. Therefore, the optimization is performed over physically allowed initial states, rather than over a lower bound evaluated for an arbitrarily chosen state. If an initial state achieving the minimum belongs to \(S\), the corresponding evolution realizes the target at \(\tau\); the OQSL is then attainable and coincides with the minimum target-reaching time under the specified dynamics.}

For the sake of a concrete demonstration, we use the Bloch angle~\cite{PhysRevLett.120.060409,PhysRevResearch.2.023299} to define the target in this work. Bloch angle 
is the angle between two Bloch vectors. A $d$-dimensional density matrix $\rho$ can be represented by a Bloch vector via the equation 
$\rho=(I+\sqrt{d(d-1)/2}\,\vec{r}\cdot\vec{\sigma})/d$~\cite{nielsen2010quantum}, where $\vec{\sigma}=(\sigma_1, \sigma_2,..., \sigma_{d^2-1})$ 
is a vector of the SU(d) generators and $\vec{r}$ is the Bloch vector. The Bloch angle between a quantum state and its evolved state is 
$\Theta(\rho,t)=\arccos\left(\frac{\vec{r}\cdot\vec{r}(t)}{|\vec{r}||\vec{r}(t)|}\right)$,
where $\vec{r}(t)$ is the evolved Bloch vector of the initial state and $|\cdot|$ is the norm of the vector.  {In our photonic implementation, the effective evolution-time parameter \(t\) is set by calibrated optical controls implementing the prescribed dynamics. At each sampled \(t\), quantum-state tomography provides the evolved density matrix, from which we calculate the Bloch angle relative to the reconstructed initial state. We estimate the earliest experimentally resolved crossing of \(\Theta_{\mathrm{tar}}\) by interpolation between adjacent sampled points (see Methods).}  {Our experiments are designed to test the attainability of the theoretically predicted OQSL using selected optimal states and comparison states under the implemented dynamics, rather than to perform an independent experimental optimization over the full state space.}

\begin{figure*}[tp]
\centering
\includegraphics[width=\linewidth]{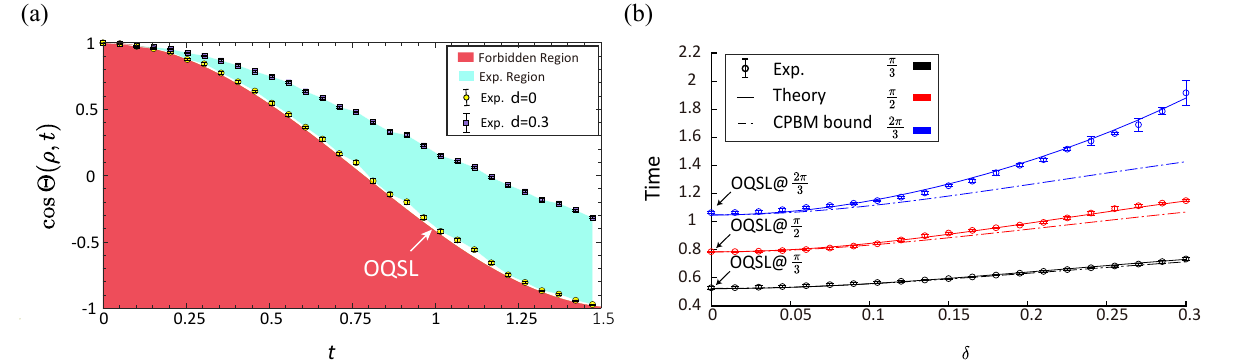}
\caption{\textbf{Qutrit dynamics and target-reaching times for different initial-state coherences.}
(a) Evolution of $\cos\Theta(\rho,t)$ for the initial-state family $\rho_{\mathrm{qt}}(\delta)$, with $0\leq\delta\leq0.3$.
Here, $\delta$ controls the additional coherences in the initial state.
$\Theta(\rho,t)$ is the Bloch angle between the initial state $\rho$ and its evolved state at calibrated effective evolution time $t$.
Yellow circles and purple squares show experimental data for $\delta=0$ and $\delta=0.3$, respectively.
The cyan region spans the dynamics of the investigated initial-state family, whereas the red region is forbidden by the OQSL.
(b) Target-reaching times as functions of $\delta$.
Black, red, and blue correspond to the target angles $\Theta_{\mathrm{tar}}=\pi/3$, $\pi/2$, and $2\pi/3$, respectively.
Open circles show experimental estimates, and solid lines show theoretical predictions.
Dash-dotted lines show the Campaioli-Pollock-Binder-Modi (CPBM) lower bound.
The theoretical target-reaching times at $\delta=0$ coincide with the operational quantum speed limit (OQSL) for all three targets.
Experimental target-reaching times are estimated by linear interpolation between the earliest adjacent sampled times bracketing $\Theta_{\mathrm{tar}}$.
Error bars represent one standard deviation from Poisson-resampled photon counts propagated through tomography and the corresponding angle or target-reaching-time calculation.
}
\label{fig:error_target}
\end{figure*}

\subsection*{Multilevel system and its experimental realization}

Multilevel system is a major system in the study of QSL, where attainability is one of the most critical challenges for LBT QSLs.  {For pure-state orthogonalization, simultaneous saturation of the MT and ML bounds requires a balanced superposition supported on two energy eigenstates.} 
 {For a time-independent \(d\)-level Hamiltonian \(H\), the maximum possible angular speed in the Bloch representation is determined by the largest spectral gap \(E_{\max}-E_{\min}\). Consequently, no admissible initial state can reach a prescribed Bloch angle faster than
$\tau_H=\Theta_{\rm tar}/(E_{\max}-E_{\min})$}.
This minimum time can be attained by the states~\cite{PhysRevResearch.2.023299} 
\begin{equation}\label{optstate}
\sum_{i=0}^{d-1}\frac{1}{d}\ket{E_i}\bra{E_i}+\xi\ket{E_{\min}}\bra{E_{\max}}+\xi^*\ket{E_{\max}}\bra{E_{\min}},
\end{equation}
where $\ket{E_i}$ is the $i$th eigenstate of $H$, and $\ket{E_{\max}}$ ($\ket{E_{\min}}$) is the eigenstate with respect to $E_{\max}$ ($E_{\min}$). $d$ is the dimension 
of $H$. The complex coefficient $\xi$ satisfies $|\xi|\in (0,1/d]$. The quantum states in Eq.~(\ref{optstate}) indicate that  {the evolving state contains coherence only between the extremal-energy eigenstates, because coherence associated with smaller energy gaps contributes a slower phase evolution and cannot increase the maximal angular speed. The states in Eq. (\ref{optstate}) have uniform energy-basis populations and coherence only between the extremal-energy eigenstates. Thus, in dimensions \(d>2\), the optimal state is generally mixed, while its only nonzero coherence is that between \(|E_{\min}\rangle\) and \(|E_{\max}\rangle\)}.  {For \(d=2\), the pure-state endpoint \(|\xi|=1/2\) of Eq. (2) is a balanced superposition of the two energy eigenstates. Its energy uncertainty and mean energy above the ground state both equal \((E_{\max}-E_{\min})/2\). Hence, for orthogonalization at \(\Theta_{\mathrm{tar}}=\pi\), \(\tau_H=\pi/(E_{\max}-E_{\min})\) coincides with the saturated MT and ML bounds.} 

In this work, we use a photonic qutrit system to experimentally present the OQSL as an attainable evolution time. 
As depicted in Fig.~\ref{fig:implementation}, in our experiment, qutrit states are encoded in three optical path modes with specific polarization of photons,  
which is equivalent to a three-level system. From bottom to top, the three optical modes correspond to the ground state ($\ket{0}$), 
the first excited state ($\ket{1}$), and the second excited state ($\ket{2}$), respectively. We use calcite beam displacers (BDs), half-wave plates (HWPs) 
and quarter-wave plates (QWPs) to control the state of photons. Specifically, the wave plates can be used to change the polarization of photons. Vertically 
polarized photons can pass through BDs directly while horizontally polarized photons will undergo a higher optical path transformation. By combining both BDs 
and wave plates, the state of photons can be well manipulated according to our purpose. The heralding photon pair is generated by parametric downconversion 
process with one being injected into the ground state optical path and the other being detected directly by the single-photon counting module (SPCM). After passing 
through the state preparation module in Fig.~\ref{fig:implementation}(a), the single photon can be prepared in a pure state of the form $\ket{\psi}=\sin(2\theta_{1})
\cos(2\theta_{2})\ket{0}+\sin(2\theta_{1})\sin(2\theta_{2})\ket{1}+\cos(2\theta_{1})\ket{2}$. The time evolution of the qutrit is realized by the combination of QWPs 
and HWPs, and the effective evolution time is controlled by the HWP orientation angles. Detailed descriptions about the time evolution are provided in the Materials and Methods. At the end, photons will be detected in measurement 
module, and the SPCM detection events provide the photon counts for each measurement projection. 

In our system, neighboring energy levels are separated by one, i.e., $E_1-E_0=1$ and $E_2-E_1=1$. The unitary evolution corresponds to the 
change of phases in different energy levels in the state. Due to the form of optimal states given in Eq.~(\ref{optstate}), the coherence between
different energy levels except the lowest and highest energy levels will reduce the evolution speed. To illustrate this fact, we prepare the qutrit in the form 
\begin{equation}
\rho_{\mathrm{qt}}(\delta)=\left(\begin{matrix}
\frac{1}{3}&\delta&\frac{1}{3}\\
\delta&\frac{1}{3}&\delta\\
\frac{1}{3}&\delta&\frac{1}{3}
\end{matrix}\right)
\end{equation}
in the basis $\{|0\rangle,|1\rangle,|2\rangle\}$, and examine how the additional coherences controlled by $\delta$ affect the target-reaching time. Here, $\delta$ is taken to be real.
When $\delta$ is zero, $\ket{1}$ and $\ket{0}$ 
($\ket{2}$ and $\ket{1}$) present no coherence, and the associated quantum states can reach the OQSL, as predicted by the theory~\cite{PhysRevResearch.2.023299}. 
To obtain results for different values of $\delta$, we mix the collected data of two initial quantum states, $\ket{\psi_1}=(\ket{0}+\ket{1}+\ket{2})/\sqrt{3}$ and
$\ket{\psi_2}=(\ket{0}-\ket{1}+\ket{2})/\sqrt{3}$. The mixture ratio is determined by the value of $\delta$. We measure the final states after the evolution by 
quantum tomography~\cite{PhysRevA.40.2847,PhysRevA.64.052312}, and the details can be found in the supplementary material. The experimental results are given in 
Fig.~\ref{fig:error_target}. 

The experimental evolution time for the states with $\delta\in [0,0.3]$, which compose the experimental region (cyan region), is shown in Fig.~\ref{fig:error_target}(a). In this region, $\rho_{\mathrm{qt}}(\delta\neq 0)$ always needs more time to reach the target than $\rho_{\mathrm{qt}}(\delta=0)$ 
(yellow circles), which confirms the theoretical prediction that $\rho_{\mathrm{qt}}(\delta=0)$ provides the minimum time to reach the target angle, 
regardless of its value. This result also indicates that no state can fulfill the target at the time in the forbidden region (red region). To more precisely 
show the effect of $\delta$ on the evolution time to reach the target, this time is measured in the experiment as a function of $\delta$ for different 
target angles, including $\pi/3$ (black circles), $\pi/2$ (red circles), and $2\pi/3$ (blue circles), as shown in Fig.~\ref{fig:error_target}(b).
The experimental results coincide with the theoretical calculations (solid lines), and $\rho_{\mathrm{qt}}(\delta=0)$ indeed reaches the OQSL for 
all target angles. Besides, the Campaioli-Pollock-Binder-Modi (CPBM)~\cite{PhysRevLett.120.060409} bound is also shown in the plot (dash-dotted lines). It coincides with the target-reaching time only at $\delta=0$, where it reduces to the OQSL.

\begin{figure}
\centering
\includegraphics[width=0.8\linewidth]{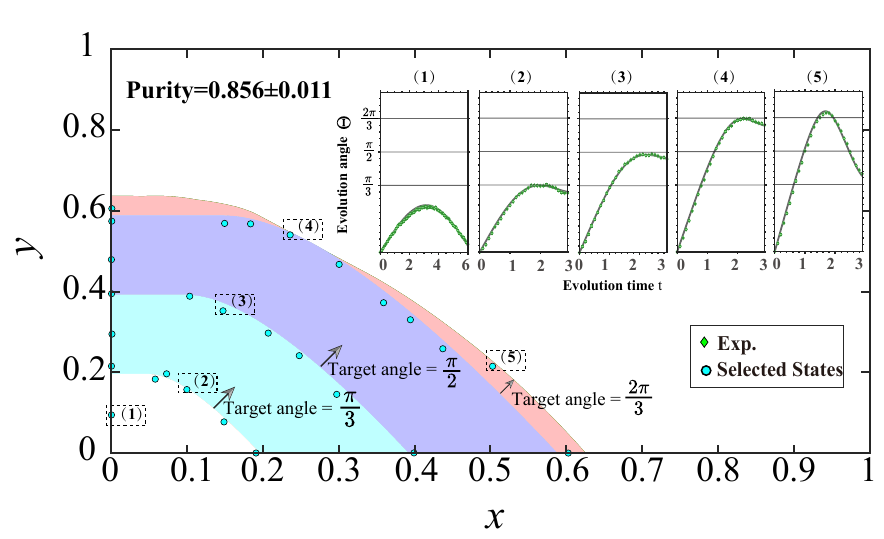}
\caption{\textbf{Reachable initial-state sets for prescribed Bloch-angle targets at fixed purity.}
Results are shown for purity $P=\mathrm{Tr}(\rho^2)=0.856\pm0.011$.
The coordinates are $x=r_2^2+r_5^2$ and $y=r_1^2+r_3^2+r_4^2+r_6^2$, where $r_i$ are components of the initial qutrit Bloch vector.
The union of the cyan, purple, and pale-pink regions forms the reachable set for $\Theta_{\mathrm{tar}}=\pi/3$.
The purple and pale-pink regions together form the reachable set for $\Theta_{\mathrm{tar}}=\pi/2$.
The pale-pink region alone forms the reachable set for $\Theta_{\mathrm{tar}}=2\pi/3$.
Cyan circles denote the 27 experimentally prepared initial states used to examine these sets.
The numbered dashed boxes identify the five initial states whose dynamics are displayed in the corresponding insets (1)--(5).
Each inset shows the Bloch angle $\Theta(\rho,t)$ relative to the initial state $\rho$ as a function of calibrated effective evolution time $t$.
Green diamonds show experimental results, and solid black curves show theoretical predictions.
Horizontal lines indicate the target angles $\pi/3$, $\pi/2$, and $2\pi/3$.
Inset error bars represent one standard deviation of the Bloch angles obtained from Poisson-resampled tomographic reconstructions.}
\label{fig:set}
\end{figure}

 {The reachable sets considered here are defined with respect to prescribed Bloch-angle targets. For the unitary qutrit dynamics studied here, these sets can equivalently be specified using relative purity, \(f(t)=\operatorname{Tr}[\rho_0\rho(t)]/\operatorname{Tr}(\rho_0^2)\), a measure used in previous QSL formulations~\cite{Campo2013}. At a fixed initial purity \(P=\operatorname{Tr}(\rho_0^2)>1/3\), the Bloch-angle target \(\Theta_{\mathrm{tar}}\) corresponds to the relative-purity target \(f_{\mathrm{tar}}=(1+(3P-1)\cos\Theta_{\mathrm{tar}})/3P\). Using this corresponding relative-purity target in place of the Bloch-angle target leaves the reachable set unchanged. We use the Bloch-angle parametrization throughout the following analysis.} In this work, we 
exhibit the reachable state sets with fixed purity for different target angles. The theoretical and experimental results for 
target angles $\pi/3$, $\pi/2$, $2\pi/3$ are given in Fig.~\ref{fig:set}. With a fixed purity, the shapes of $\mathcal{S}$ are determined by two parameters $x$ 
and $y$~\cite{PhysRevA.104.052432} defined by $x=r_2^2+r_5^2$ and $y=r_1^2+r_3^2+r_4^2+r_6^2$ with $r_i$ the $i$th entry of the Bloch vector. The generators of $\mathrm{SU}(3)$ are listed in the supplementary material. Different targets 
will lead to different boundaries of the sets, and some states around the boundaries are selected in the experiment to exhibit and check the shape. The fidelity 
between the ideal initial states and the experimental states is  {approximately} $99.5\%$. The time evolution of $\Theta(\rho,t)$ for 5 selected states (denoted by (1) to (5) 
in the plot) is presented in the subplots and all the others can be found in the supplementary material. The evolution of the state (4) vividly shows that the 
maximum angle that the states on the boundary can reach is just the target angle. The experimental result confirms the theory that all the colored regions constitute the set $\mathcal{S}_{\Theta_{\mathrm{tar}}=\pi/3}$, the purple and pale pink regions constitute $\mathcal{S}_{\Theta_{\mathrm{tar}}=\pi/2}$, and the pale pink region is 
$\mathcal{S}_{\Theta_{\mathrm{tar}}=2\pi/3}$. This phenomenon is due to the theorem that $\mathcal{S}_{\Theta_{\mathrm{tar,1}}}\subseteq\mathcal{S}_{\Theta_{\mathrm{tar,2}}}$ 
when $\Theta_{\mathrm{tar,1}}\geq \Theta_{\mathrm{tar,2}}$, which comes from the continuity of the evolution. 

\subsection*{Open system and its experimental realization}

Apart from the unitary process, QSL also plays an essential role~\cite{Campo2013} in open quantum systems, especially in the noisy 
intermediate-scale quantum (NISQ) era. Most LBT QSLs are not  {attainable} in open systems. However, in this case 
the OQSL can still provide the systematic minimum time to reach the target, indicating that the OQSL can discover the true behaviors of the minimum evolution 
time reaching the target. A common description of open systems is the master equation $\partial_t\rho(t)=-i[H,\rho(t)]+\sum_i\gamma_i\left[L_i\rho(t)L_i^{\dagger}
-\frac{1}{2}\{L_i^{\dagger}L_i,\rho(t)\}\right]$ with $L_i$ the $i$th Lindblad operator. For the sake of experimentally illustrating the OQSL in open quantum systems 
and discovering true behaviors of the minimum evolution time reaching the target, the spontaneous emission process is realized and discussed in the experiment. For 
this process, the Hamiltonian reads $H=-\omega_0\sigma_z/2$ where $\sigma_{x,y,z}$ are the Pauli matrices and $\sigma_\pm=(\sigma_x\mp i\sigma_y)/2$. 
 {The Lindblad equation induces an affine evolution of the qubit Bloch vector. We parameterize the initial state as
$
\vec r_0=\eta(\sin\alpha\cos\phi,\sin\alpha\sin\phi,\cos\alpha),$
where \(\eta=|\vec r_0|\) determines the initial purity, \({\rm Tr}(\rho_0^2)=(1+\eta^2)/2\). Solving the master equation yields the evolved Bloch vector \(\vec r(t)\). Substitution of \(\vec r_0\) and \(\vec r(t)\) into the Bloch-angle target condition, $\cos\Theta_{\rm tar}
=\vec r_0\cdot\vec r(t)/|\vec r_0||\vec r(t)|$,
gives the reachable-state condition}~\cite{PhysRevResearch.2.023299}
\begin{equation}\label{set_open}
\left\{\vec{r}\,|\cos\Theta_{\mathrm{tar}}=\frac{\sin^2\alpha\cos\left(\omega_0t\right.)+\chi\cos\alpha}{\sqrt{\sin^2\alpha+\chi^2}},\exists t\right\},
\end{equation}
where $\chi=\cos\alpha\exp(-\gamma t/2)+2\sinh{(\gamma t/2)}/\eta$. 
 {Eq.~(\ref{set_open}) specifies which pairs of \((\eta,\alpha)\) can reach the prescribed target. The OQSL is obtained by minimizing the first solution of this equation over the admissible initial-state directions. For the spontaneous emission dynamics considered here, in the low-purity regime, the optimization gives \(\alpha_{\mathrm{opt}}=\pi/2+\Theta_{\mathrm{tar}}\) and \(\tau_{\mathrm{OQSL}}\approx\eta\sin\Theta_{\mathrm{tar}}/\gamma\). 
Thus, at fixed target angle, a smaller initial Bloch-vector length \(\eta\), corresponding to a lower-purity initial state, can yield a shorter attainable target-reaching time}.
\begin{figure}
\centering
\includegraphics[width=0.6\linewidth]{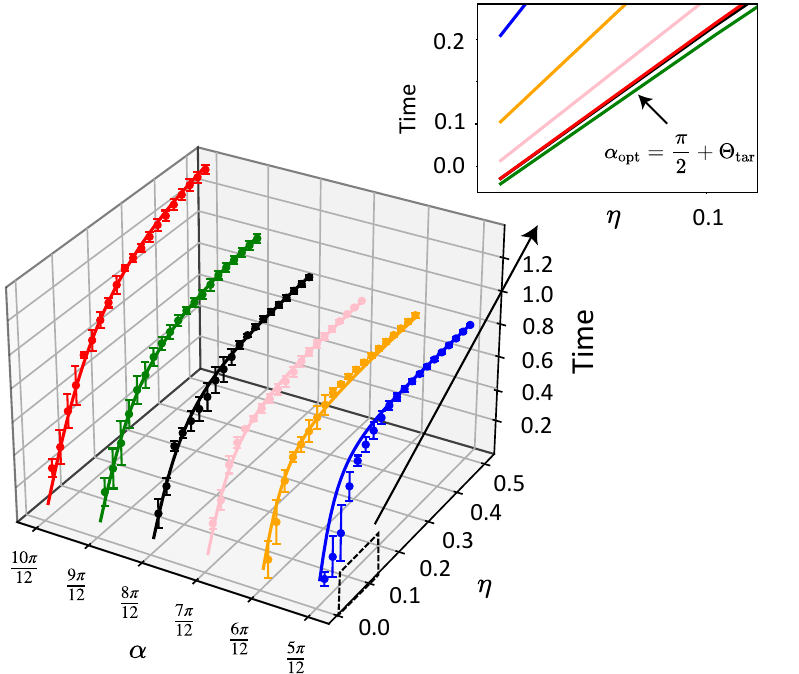}
\caption{\textbf{Target-reaching times for qubit spontaneous-emission dynamics at different initial-state directions and purities.}
Here, $\alpha$ is the polar angle of the initial Bloch vector, and $\eta$ is its length.
The corresponding initial-state purity is $(1+\eta^2)/2$.
The azimuthal angle is fixed at $\phi=0$ for all initial states.
Experimental data points with error bars show target-reaching times, and solid curves show theoretical predictions.
Blue, orange, pale pink, black, green, and red correspond to $\alpha=5\pi/12$, $6\pi/12$, $7\pi/12$, $8\pi/12$, $9\pi/12$, and $10\pi/12$, respectively.
Time denotes the calibrated effective evolution time required to reach the prescribed Bloch angle.
The target angle is $\Theta_{\mathrm{tar}}=\pi/4$.
The spontaneous-emission rate and energy-gap parameter are set to $\gamma=0.1$ and $\omega_0=1$, respectively.
The inset enlarges the theoretical curves in the low-$\eta$ regime.
The green curve corresponds to $\alpha_{\mathrm{opt}}=\pi/2+\Theta_{\mathrm{tar}}=3\pi/4$, the theoretically optimal direction in the low-purity regime.
Error bars represent one standard deviation obtained by propagating Poisson-resampled photon counts through state reconstruction and target-reaching-time estimation.}
\label{open_results}
\end{figure}

In the experiment, the qubit states $\ket{V}$ and $\ket{H}$ are encoded in two optical polarization modes of photons. In the state preparation module, the photons 
are prepared in a pure state of the form $|\psi \rangle=\sin(2\theta)\ket{H}+\cos(2\theta )\ket{V}$. The spontaneous emission process can be realized by an amplitude 
damping process followed by a unitary evolution. To realize the amplitude damping channel, a portion of the vertical polarization (representing the excited state) is transformed into horizontal polarization (representing the ground state) and loses coherence with the rest of the state when the path modes are ignored. The action of the Hamiltonian is  
realized by a unitary operation with two QWPs and an HWP. For detailed descriptions of the time evolution, refer to the Materials and Methods. Hence, the process of spontaneous emission is realized in our setup. In the end, we realize quantum state
tomography on the polarization of photons using the combination of HWPs and QWPs and the average fidelity of  {prepared initial states} exceeds $99.9\%$. 

The experimental results are given in Fig.~\ref{open_results}, which confirm the existence of a counterintuitive phenomenon predicted by the theory of 
OQSL~\cite{PhysRevResearch.2.023299}. Different from most quantum information scenarios where purity is a valuable resource, here the reduction of purity would 
instead speed up the evolution to reach the target. For a small, fixed initial Bloch-vector length $\eta$, the fastest initial state needs to fit the optimal value of $\alpha$, i.e., 
$\alpha_{\mathrm{opt}}=\pi/2+\Theta_{\mathrm{tar}}$, and the shortest time is approximately $\eta\sin\Theta_{\mathrm{tar}}/\gamma$. The experimental result fits this equation 
within the tolerance.  {The larger time uncertainties at smaller \(\eta\) arise from the increased sensitivity of the reconstructed angle to Bloch-vector errors, together with the local slope of the angular trajectory at the target crossing; the plotted uncertainties are evaluated by propagating Poissonian count fluctuations through the complete reconstruction and interpolation procedure.} The discovery and experimental confirmation of this counterintuitive phenomenon provide a new perspective on the application of mixed states, 
especially in the NISQ era.

\section*{Discussion}
In this work, a QSL is experimentally investigated in multilevel and open systems on the photonics platform. Using calibrated effective evolution-time parameters and quantum-state tomography, we verify the attainability of the theoretically predicted OQSL. The experimental results in the qutrit system 
confirm theoretical predictions of the OQSL, such as the fact that the optimal states giving the fastest evolution speed are mixed states. The reachable state 
set is also experimentally exhibited and checked. By using an amplitude damping channel to simulate the spontaneous emission process, the experimental results confirm the counterintuitive phenomenon predicted 
by the OQSL that the increasing impurity can speed up the evolution to reach a given target. 

Our work addresses a central QSL question of which state evolves fastest for a given Hamiltonian and target.  {Our results show that initial-state purity alone does not determine the minimum time required to reach a prescribed Bloch-angle target, and lower purity can speed up the evolution. This suggests a possible role for mixed-state engineering in control tasks defined by angular targets. Such an advantage is task dependent, however, and does not by itself imply faster quantum computation or higher-fidelity state preparation. The relevance of this advantage to a specific application depends on whether the prescribed Bloch-angle target captures the requirements of that task.}

\section*{Methods}
\subsection*{Experimental details for the multilevel system: preparation and evolution}

We use beam displacers (BDs) and waveplates to prepare qutrit states encoded in three optical path modes. After passing through a polarizing beam splitter (PBS), single photons initially in the state $|0\rangle \otimes |H\rangle$ are then rotated by $\text{HWP}_{A}$ at an angle of $\theta_{A}$ to obtain the superposition state
\begin{equation}
    |\psi_{1}\rangle=|0\rangle \otimes (\cos 2\theta_{A} |H\rangle +\sin 2\theta_{A}|V\rangle ).
\end{equation}
By applying $\text{BD}_1$, horizontally polarized photons are directed to path 1, while vertically polarized photons remain unchanged. Thus, the state of the photons after passing through $\text{BD}_{1}$ becomes
\begin{equation}
    |\psi_{2}\rangle =\sin 2\theta_{A}|0\rangle \otimes |V\rangle +\cos 2\theta_{A}|1\rangle \otimes |H\rangle.
\end{equation}
The HWP following $\text{BD}_1$ in path 1 is set to zero degrees and serves to compensate for the optical path difference while preserving the photons' polarization. In path 0, photons pass through $\text{HWP}_{B}$, which is set at an angle $\theta_B$. As a result, the output state after the $\text{HWP}$ becomes
\begin{equation}
    |\psi_{3}\rangle =\sin 2\theta_{A}|0\rangle \otimes (\sin 2\theta_{B}|H\rangle -\cos(2\theta_{B})|V\rangle )+\cos 2\theta_{A}|1\rangle \otimes |H\rangle .
\end{equation}
After passing through $\text{BD}_{2}$, the photon state is transformed into
\begin{equation}
    |\psi_{4}\rangle =-\sin 2\theta_{A}\cos 2\theta_{B}|0\rangle \otimes |V\rangle +\sin 2\theta_{A}\sin 2\theta_{B}|1\rangle \otimes |H\rangle +\cos 2\theta_{A} |2\rangle \otimes |H\rangle .
\end{equation}
Applying the $\text{HWP}$ after $\text{BD}_2$ at a $45^\circ$ angle swaps the states $|H\rangle$ and $|V\rangle$, resulting in the state
\begin{equation}
    |\psi_{5}\rangle =-\sin 2\theta_{A}\cos 2\theta_{B}|0\rangle \otimes |H\rangle +\sin 2\theta_{A}\sin 2\theta_{B}|1\rangle \otimes |V\rangle +\cos 2\theta_{A}|2\rangle \otimes |V\rangle .
\end{equation}
There is an additional 'minus' sign preceding $|0\rangle$, which will be canceled out in subsequent steps. 

In our model, the Hamiltonian of the qutrit system can be expressed as  
\begin{equation}
    H=E_0|0\rangle\langle 0|+E_{1}|1\rangle \langle 1|+E_{2}|2\rangle \langle 2|.
\end{equation}
In our experiment we set $E_0=0,E_1=1,E_2=2$. Consider the time evolution of an arbitrary qutrit state $|\psi(0) \rangle=a|0\rangle+b|1\rangle+c|2\rangle$ at time $t=0$. After evolving for a time $t$, the state becomes 
\begin{equation}
    |\psi(t)\rangle =e^{-iHt}|\psi(0)\rangle =a|0\rangle +be^{-iE_{1}t}|1\rangle +c e^{-iE_{2}t}|2\rangle \label{eq:qutrit evolution}.
\end{equation}
To simulate this process, we place three $\text{HWPs}$ at three optical paths between two QWPs which are fixed at $45^\circ$ to form three QWP-HWP-QWP (QHQ) configurations. The $\text{HWP}$ at the bottom path is fixed at $0^\circ$, while the $\text{HWPs}$ at the middle and upper paths are set at angles $\phi_{1}$ and $\phi_{2}$, respectively. The effect of these configurations on the qutrit state can be described as
\begin{equation}
    U=|0\rangle \langle 0|\otimes U_{\text{QHQ}}(0)+|1\rangle \langle 1|\otimes U_{\text{QHQ}}(\phi_{1})+|2\rangle \langle2|\otimes U_{\text{QHQ}}(\phi_{2}).
\end{equation}
The transformed qutrit state can be expressed as
\begin{equation}
    \begin{aligned}
    |\psi_{6}\rangle &=U|\psi_5\rangle\\
    &=-i(\sin 2\theta_{A}\cos 2\theta_{B}|0\rangle \otimes |H\rangle +e^{i 2\phi_{1}}\sin 2\theta_{A}\sin 2\theta_{B}|1\rangle \otimes |V\rangle + e^{i 2\phi_{2}}\cos 2\theta_{A} |2\rangle \otimes |V\rangle). 
    \end{aligned}
\end{equation}
By factoring out a common phase factor, the state remains unchanged. Therefore, the transformed state becomes
\begin{equation}
    |\psi_{6} \rangle= \sin 2\theta_{A}\cos 2\theta_{B}|0\rangle \otimes |H\rangle +\sin 2\theta_{A}\sin 2\theta_{B} e^{i 2\phi_{1}}|1\rangle \otimes |V\rangle +\cos 2\theta_{A} e^{i2\phi_{2}}|2\rangle \otimes |V\rangle.
\end{equation}
Comparing this with Eq.~(\ref{eq:qutrit evolution}), we can set $2\phi_{1}=-E_{1}t,2\phi_{2}=-E_{2}t$ to simulate the time evolution of the qutrit state. 

 {\subsection*{Determination of target-reaching times}}

The effective evolution-time parameter \(t\) was implemented through calibrated optical phase settings of the QHQ modules. For the qutrit dynamics considered here, the phase settings were chosen to implement the target unitary evolution according to \(2\phi_1=-E_1t\) and \(2\phi_2=-E_2t\), where \(E_1\) and \(E_2\) are the relevant energy parameters. Thus, throughout this work, \(t\) denotes a calibrated effective evolution-time parameter of the implemented dynamics.
For each value of the mixedness parameter \(\delta\), we reconstructed the qutrit density matrix \(\rho(t_i)\) at 61 calibrated effective evolution times \(t_i\) uniformly distributed over the interval \(0\leq t\leq 3\). The nominal sampling interval was therefore \(\Delta t=0.05\). The angle between the initial state and the state at time \(t_i\) is calculated as
\begin{equation}
    \Theta(t_i)=
\arccos\left[
\frac{3\operatorname{Tr}\left(\rho(0)\rho(t_i)\right)-1}
{\sqrt{\left[3\operatorname{Tr}\left(\rho(0)^2\right)-1\right]
\left[3\operatorname{Tr}\left(\rho(t_i)^2\right)-1\right]}}
\right].
\end{equation}

For a prescribed target angle \(\Theta_{\mathrm{tar}}\), the target-reaching time was defined as the earliest crossing of \(\Theta_{\mathrm{tar}}\) on the initial evolution branch. Specifically, we identified the earliest pair of adjacent sampling times \(t_{i-1}\) and \(t_i\) satisfying
\begin{equation}
    \Theta(t_{i-1})\leq\Theta_{\mathrm{tar}}<\Theta(t_i).
\end{equation}

We then estimated the target-reaching time by linear interpolation between the two bracketing points,
\begin{equation}
    t_{\mathrm{reach}}
=
t_{i-1}
+
\frac{\Theta_{\mathrm{tar}}-\Theta(t_{i-1})}
{\Theta(t_i)-\Theta(t_{i-1})}
\left(t_i-t_{i-1}\right).
\end{equation}
This procedure avoids assigning the target-reaching time to the first discrete point exceeding the target angle. For all values of \(\delta\) investigated in Fig. 3, the target angles \(\pi/3\), \(\pi/2\), and \(2\pi/3\) were crossed before the first maximum of the reconstructed angle trajectory. The reported values therefore correspond to the earliest experimentally resolved target crossings on the initial monotonic branch.
To quantify the uncertainty associated with photon-counting statistics, we generated 30 Poisson-resampled count data sets for each value of \(\delta\). Each resampled data set was processed using the same density-matrix reconstruction and target-crossing procedure. The error bars in Fig. 3 represent one standard deviation of the resulting distribution of 
$t_{\mathrm{reach}}$. 

\subsection*{Experimental details for the open system: preparation and evolution}
The spontaneous emission process is governed by the following master equation,
\begin{equation}
    \frac{d\rho}{dt}=-i[H,\rho]+\gamma\left[\sigma_-\rho\sigma_+-\frac{1}{2}\{\sigma_+\sigma_-,\rho\}\right],
\end{equation}
where $H = -\frac{1}{2} \omega_0 \sigma_z$, $\sigma_- = |0\rangle\langle 1|$, and $\sigma_+ = |1\rangle\langle 0|$. Here, $\omega_0$ denotes the energy gap between the excited state and the ground state, while $\gamma$ characterizes the spontaneous emission rate. As shown in Ref. \cite{nielsen2010quantum}, the analytical solution to this equation can be expressed as
\begin{equation}
\rho(t)=e^{-iH t}(K_0(t)\rho(0) K_0 ^\dagger(t) +K_1(t)\rho(0)K_1 ^\dagger (t))e^{iHt},
\label{eq:open_evolution}
\end{equation}
where $K_0$ and $K_1$ are the Kraus operators of the amplitude-damping channel. The explicit expressions of these operators are
\begin{equation}
K_{0}=\begin{pmatrix}
1 & 0 \\
0 & \sqrt{ 1-p }
\end{pmatrix},\qquad K_{1}=\begin{pmatrix}
0 & \sqrt{ p } \\
0 & 0
\end{pmatrix},
\end{equation}
where $p=1-e^{-\gamma t}$ denotes the probability of the excited state $|1\rangle$ decaying to the ground state $|0\rangle$. Consequently, the time evolution of a spontaneous emission system can be simulated by separately implementing an amplitude damping channel and a unitary evolution.

The initial logical qubit state is specified in the $H/V$ basis as
\begin{equation}
|\psi_{\mathrm{in}}\rangle
=\sin(2\theta_C)|H\rangle+\cos(2\theta_C)|V\rangle,
\label{eq:logical-input}
\end{equation}
with $\rho_{\mathrm{in}}
=|\psi_{\mathrm{in}}\rangle\langle\psi_{\mathrm{in}}|$.
In the optical implementation, the $H$ and $V$ components occupy
the lower and upper paths, respectively, while preserving their
relative coherence.

The combined wave-plate operations in the upper path implement
the net polarization transformation
\begin{equation}
|V\rangle
\longmapsto
\sqrt{p}|H\rangle+\sqrt{1-p}|V\rangle,
\label{eq:upper-path-transformation}
\end{equation}
where $p=\sin^2(2\theta_D)$ in the wave-plate convention used here.
The horizontally polarized component in the lower path remains
unchanged. The second BD routes the $V$ component from the upper
input path and the $H$ component from the lower input path into
the same lower output path, while the converted $H$ component
is directed into the upper output path. The resulting joint state is
\begin{equation}
\begin{aligned}
|\Psi_{\mathrm{AD}}\rangle={}&
\sqrt{p}\cos(2\theta_C)|H\rangle|p_0\rangle\\
&+\left[
\sin(2\theta_C)|H\rangle
+\sqrt{1-p}\cos(2\theta_C)|V\rangle
\right]|p_1\rangle,
\end{aligned}
\label{eq:amplitude-damping-output}
\end{equation}
where $|p_0\rangle$ and $|p_1\rangle$ denote the orthogonal
upper and lower output path modes, respectively.

Tracing over the output path degree of freedom gives
\begin{equation}
\begin{aligned}
\rho_{\mathrm{AD}}
&=\operatorname{Tr}_{\mathrm{path}}
\left(
|\Psi_{\mathrm{AD}}\rangle
\langle\Psi_{\mathrm{AD}}|
\right)\\
&=K_0\rho_{\mathrm{in}}K_0^\dagger
+K_1\rho_{\mathrm{in}}K_1^\dagger,
\end{aligned}
\label{eq:reduced-amplitude-damping}
\end{equation}
with $K_0$ and $K_1$ defined above. Thus, the optical network
implements the amplitude-damping channel on the logical input
qubit, with the output qubit encoded in polarization. The same
channel acts linearly on mixed input density matrices.

Polarization tomography is performed by summing the photon counts
for each polarization projection over both output paths. This
implements the trace over the auxiliary output path modes rather
than postselection of a single path.
\section*{Supplementary Materials}
The Supplementary Materials include:\\
Supplementary Text Sections S1 to S10\\
Figs. S1 to S5\\
Tables S1 to S2.

\bibliographystyle{unsrt}

\noindent \textbf{Acknowledgements:} 
The authors thank Dr.\,M. Zhang for helpful discussions.

\noindent \textbf{Funding:}
  This work was supported by National Natural Science Foundation   of   China (Grants No. 12347104, No. U24A2017, No. 12461160276, No. 12175075, No. 12575013, No. 12504418, No. 12547103), the National Key Research and Development Program of China (Grants No. 2023YFC2205802), Natural Science Foundation of Jiangsu Province (Grants No. BK20243060, BK20233001), in part by State Key Laboratory of Advanced Optical Communication Systems and Networks, China.\\
\noindent \textbf{Author Contributions:} B.W., J.W. and L.Z. conceived and designed the experiment, B.W., L.X. and Q.W. performed the experiment, H.Y and J.L. analyzed the data, B.W., J.L. and L.Z.  co-wrote the paper. L.Z. supervised the work. All authors have read and approved the manuscript. \\
\noindent \textbf{Competing Interests:} The authors declare no competing financial or non-financial interests.\\
\noindent \textbf{Data and materials availability:} The experimental data supporting the findings of this study are available in Zenodo at https://doi.org/10.5281/zenodo.23235365.

\bibliography{reference.bib}

\clearpage
\section*{Figure legends}

\noindent
\textbf{Figure 1. Schematic illustration of the operational quantum speed limit (OQSL).}
For fixed dynamics and a prescribed target, initial states are classified into reachable and unreachable sets, shown in blue and red, respectively.
The green region represents the target set.
Blue and purple circles denote initial states in the reachable and unreachable sets, respectively.
Black arrows illustrate evolution trajectories, whereas red crosses indicate failure to reach the target.
The red dashed ellipse highlights an optimal trajectory.
The OQSL is the minimum first target-reaching time over the reachable initial-state set.
An initial state attaining this minimum is an optimal state.

\par\medskip

\noindent
\textbf{Figure 2. Photonic implementations of the unitary qutrit dynamics and the spontaneous-emission qubit channel.}
Photon pairs are generated by spontaneous parametric downconversion in a periodically poled potassium titanyl phosphate (PPKTP, KTiOPO$_4$) crystal.
The crystal is pumped by frequency-doubled Ti:sapphire laser pulses.
A polarizing beam splitter separates the photon pair.
The transmitted photon enters the experiment and is heralded by detection of the reflected photon.
(a) The qutrit is encoded in three optical path modes for the implementation of unitary dynamics.
(b) The system qubit is encoded in polarization, with optical paths serving as an ancillary degree of freedom for channel simulation.
In both setups, dashed lines separate the state-preparation, time-evolution, and measurement modules.
Red lines indicate optical propagation paths.
PBS, polarizing beam splitter; BD, beam displacer; SPCM, single-photon counting module.
HWP, half-wave plate; QWP, quarter-wave plate; E-HWP, electronically controlled half-wave plate; E-QWP, electronically controlled quarter-wave plate.

\par\medskip

\noindent
\textbf{Figure 3. Qutrit dynamics and target-reaching times for different initial-state coherences.}
(a) Evolution of $\cos\Theta(\rho,t)$ for the initial-state family $\rho_{\mathrm{qt}}(\delta)$, with $0\leq\delta\leq0.3$.
Here, $\delta$ controls the additional coherences in the initial state.
$\Theta(\rho,t)$ is the Bloch angle between the initial state $\rho$ and its evolved state at calibrated effective evolution time $t$.
Yellow circles and purple squares show experimental data for $\delta=0$ and $\delta=0.3$, respectively.
The cyan region spans the dynamics of the investigated initial-state family, whereas the red region is forbidden by the OQSL.
(b) Target-reaching times as functions of $\delta$.
Black, red, and blue correspond to the target angles $\Theta_{\mathrm{tar}}=\pi/3$, $\pi/2$, and $2\pi/3$, respectively.
Open circles show experimental estimates, and solid lines show theoretical predictions.
Dash-dotted lines show the Campaioli-Pollock-Binder-Modi (CPBM) lower bound.
The theoretical target-reaching times at $\delta=0$ coincide with the operational quantum speed limit (OQSL) for all three targets.
Experimental target-reaching times are estimated by linear interpolation between the earliest adjacent sampled times bracketing $\Theta_{\mathrm{tar}}$.
Error bars represent one standard deviation from Poisson-resampled photon counts propagated through tomography and the corresponding angle or target-reaching-time calculation.

\par\medskip

\noindent
\textbf{Figure 4. Reachable initial-state sets for prescribed Bloch-angle targets at fixed purity.}
Results are shown for purity $P=\mathrm{Tr}(\rho^2)=0.856\pm0.011$.
The coordinates are $x=r_2^2+r_5^2$ and $y=r_1^2+r_3^2+r_4^2+r_6^2$, where $r_i$ are components of the initial qutrit Bloch vector.
The union of the cyan, purple, and pale-pink regions forms the reachable set for $\Theta_{\mathrm{tar}}=\pi/3$.
The purple and pale-pink regions together form the reachable set for $\Theta_{\mathrm{tar}}=\pi/2$.
The pale-pink region alone forms the reachable set for $\Theta_{\mathrm{tar}}=2\pi/3$.
Cyan circles denote the 27 experimentally prepared initial states used to examine these sets.
The numbered dashed boxes identify the five initial states whose dynamics are displayed in the corresponding insets (1)--(5).
Each inset shows the Bloch angle $\Theta(\rho,t)$ relative to the initial state $\rho$ as a function of calibrated effective evolution time $t$.
Green diamonds show experimental results, and solid black curves show theoretical predictions.
Horizontal lines indicate the target angles $\pi/3$, $\pi/2$, and $2\pi/3$.
Inset error bars represent one standard deviation of the Bloch angles obtained from Poisson-resampled tomographic reconstructions.

\par\medskip

\noindent
\textbf{Figure 5. Target-reaching times for qubit spontaneous-emission dynamics at different initial-state directions and purities.}
Here, $\alpha$ is the polar angle of the initial Bloch vector, and $\eta$ is its length.
The corresponding initial-state purity is $(1+\eta^2)/2$.
The azimuthal angle is fixed at $\phi=0$ for all initial states.
Experimental data points with error bars show target-reaching times, and solid curves show theoretical predictions.
Blue, orange, pale pink, black, green, and red correspond to $\alpha=5\pi/12$, $6\pi/12$, $7\pi/12$, $8\pi/12$, $9\pi/12$, and $10\pi/12$, respectively.
Time denotes the calibrated effective evolution time required to reach the prescribed Bloch angle.
The target angle is $\Theta_{\mathrm{tar}}=\pi/4$.
The spontaneous-emission rate and energy-gap parameter are set to $\gamma=0.1$ and $\omega_0=1$, respectively.
The inset enlarges the theoretical curves in the low-$\eta$ regime.
The green curve corresponds to $\alpha_{\mathrm{opt}}=\pi/2+\Theta_{\mathrm{tar}}=3\pi/4$, the theoretically optimal direction in the low-purity regime.
Error bars represent one standard deviation obtained by propagating Poisson-resampled photon counts through state reconstruction and target-reaching-time estimation.
\end{document}